# A Full-Duplex USB 3.2 Gen 2×1 Device Controller Using a Kintex-7 GTX Transceiver

**Zhe Ning**[*] and **Yunhua Sun**

Institute of High Energy Physics, Chinese Academy of Sciences, Beijing 100049, China

* Corresponding author: ningzhe@ihep.ac.cn

## Abstract

We implemented a USB 3.2 Gen 2×1 device controller on a 28 nm Kintex-7 XC7K410T FPGA. A single on-chip GTX transceiver provides a 10 Gbit/s link without an external USB physical-layer transceiver (PHY). To our knowledge, this is the first report of full-duplex USB 3.2 Gen 2×1 bulk throughput measured on a Kintex-7 FPGA using its integrated GTX as the USB PHY.

The link layer retains a copy of each packet for replay, allowing the loopback application to reuse a 4 KiB on-chip payload buffer. With simultaneous host reads and writes, the mean payload rate per direction was 881.51 MB/s in one run and 880.70 MB/s in the other. The host detected no mismatches in 128 GiB of steady-state readback. Assuming independent errors with a common probability, the one-sided 95% upper confidence limit on the residual bit error rate of the returned payload is $2.72 \times 10^{-12}$.

**Keywords:** Kintex-7 FPGA; USB 3.2 Gen 2×1; full-duplex bulk transfers; detector readout; on-chip buffering

## 1 Introduction

During detector calibration, the host sends stimuli to the front end while collecting the detector response. If each write interrupts readout, the front end must buffer incoming data until readout resumes. The relevant measure of interface performance is therefore the payload rate sustained in each direction while reads and writes overlap.

Our target is 800 MB/s of payload in each direction simultaneously. At 5 Gbit/s, USB 3.2 Gen 1×1 provides at most 500 MB/s per direction after 8b/10b encoding. Gen 2×1 raises the single-lane rate to 10 Gbit/s and uses 128b/132b encoding [1].

Meeting this target on the Kintex-7, a family of 28 nm mid-range field-programmable gate arrays (FPGAs) [2], requires two design choices. The first is how to map a continuous stream of 132-bit blocks onto the 64-bit GTX interface. The second is when to release application storage for new packets while retaining the data needed for retransmission.

## 2 Related work

### 2.1 Detector and instrument readout

Xu et al. developed an optical-to-USB interface for the BESIII inner chamber readout. Their FPGA and external FX3 controller sustained 300 MB/s to the host [3]. In our earlier USB 3.0 design, we used the GTX transceiver of a Kintex-7 XC7K325T instead of an external PHY. Separate bulk read and write tests each exceeded 320 MB/s [4].

For continuous waveform acquisition, the Sipeed SLogic32U3 combines USB 3.2 Gen 2 with a 2 Gbit DDR3 buffer. Its reported rate of 800 MB/s refers to data streamed from the instrument to the host [5].

## 2.2 USB cores using FPGA transceivers

XillyUSB from Xillybus connects an FPGA transceiver to user logic through FIFOs [6]. Table 1 lists its single-stream rates on an Intel B150 host [7].

Enjoy-Digital tested USB3-PIPE at 5 Gbit/s on an Artix-7 GTP [8] and at 10 Gbit/s on a Kintex UltraScale+ XCKU3P GTY [9] and a Gowin GW5AST-138B GTR12 [10].

**Table 1.** Separate IN (device-to-host) and OUT (host-to-device) rates. A dash denotes an unreported value.

| Source | Platform or configuration | Line rate (Gbit/s) | IN (MB/s) | OUT (MB/s) |
| --- | --- | ---: | ---: | ---: |
| Xu et al. [3] | FPGA and FX3 | 5 | 300 | – |
| Ning and Sun [4] | XC7K325T / GTX | 5 | >320 | >320 |
| Sipeed [5] | SLogic32U3 with DDR3 | 10 | 800 | – |
| XillyUSB [6, 7] | Intel B150 host | 5 | 460 | 475 |
| USB3-PIPE [8] | Artix-7 / GTP | 5 | 446 | 449 |
| USB3-PIPE [9] | XCKU3P / GTY, 64-bit link | 10 | 744 | 881 |
| USB3-PIPE [9] | XCKU3P / GTY, MaxBurst 16 | 10 | 785 | 873 |
| USB3-PIPE [10] | GW5AST-138B / GTR12 | 10 | 619.6 | 749.5 |

Enjoy-Digital listed Gen 2 clocking for the Kintex-7 GTX as future work [9]. The published Kintex-7 code sets the line rate to 5 Gbit/s, and the manual reports only a build test for that configuration [11].

Chen et al. described a USB 3.0 PHY on the XC7K325T and a path to 10 Gbit/s [12]. Yin et al. proposed a 10 Gbit/s USB 3.1 interface using an FPGA transceiver [13]. Neither patent reports measured full-duplex bulk throughput on a Kintex-7 at that line rate.

# 3 Controller architecture

## 3.1 Bidirectional data path

EP0 handles device enumeration and configuration. The host writes to EP1 OUT (0x01) and reads the data back in order from EP1 IN (0x81). Each direction has its own transaction state (Fig. 1).

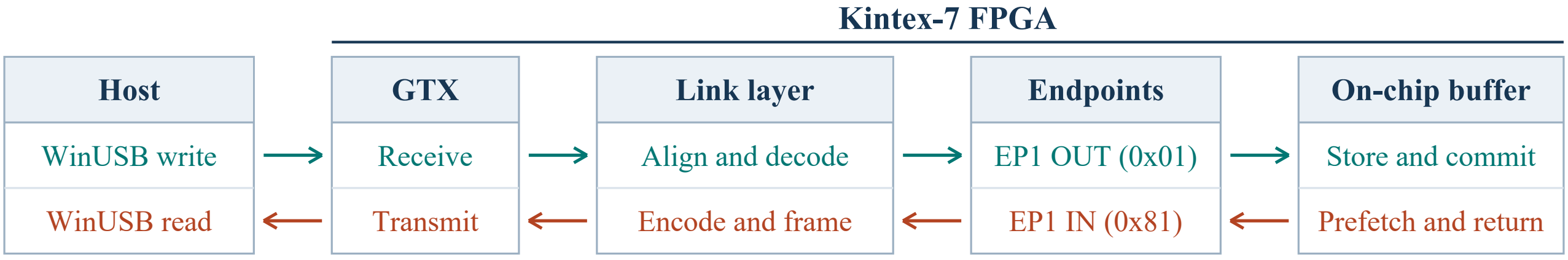

**Fig. 1.** Bulk loopback path. The host writes via OUT (top) and reads the data back via IN (bottom). EP0 is omitted.

## 3.2 Block and word alignment

The GTX handles serialization, deserialization and clock recovery [14]. Programmable logic controls receiver detection, low-frequency periodic signaling (LFPS) and link training. In the active state (U0), each GTX interface transfers 64-bit words at a nominal 156.25 MHz.

A 4-bit sync header precedes each 128-bit body. The block offset advances by four bits modulo 64 and repeats after 16 blocks, or 33 words. The receiver aligns and descrambles the blocks; the transmitter packs headers and scrambled data into consecutive 64-bit words.

## 3.3 Packet storage and reuse

The loopback application divides one block RAM into four slots of 1,024 payload bytes each. The receiver checks the valid-byte mask of each word and queues the slot index only when the packet ends at the declared length. The read path processes the indices in order. A four-entry prefetch FIFO accommodates the latency of synchronous RAM reads.

The application releases a slot as soon as the transmit path accepts the last word. The link layer retains a separate copy for replay until it receives the corresponding LGOOD header acknowledgment. A packet awaiting acknowledgment thus no longer occupies an application slot.

## 3.4 USB Type-C interface

The HD3SS3220 detects plug orientation on CC1 and CC2 and connects the active transmit and receive pairs to a single GTX channel (Fig. 2) [15, 16]. The FPGA performs serialization, deserialization and USB protocol processing.

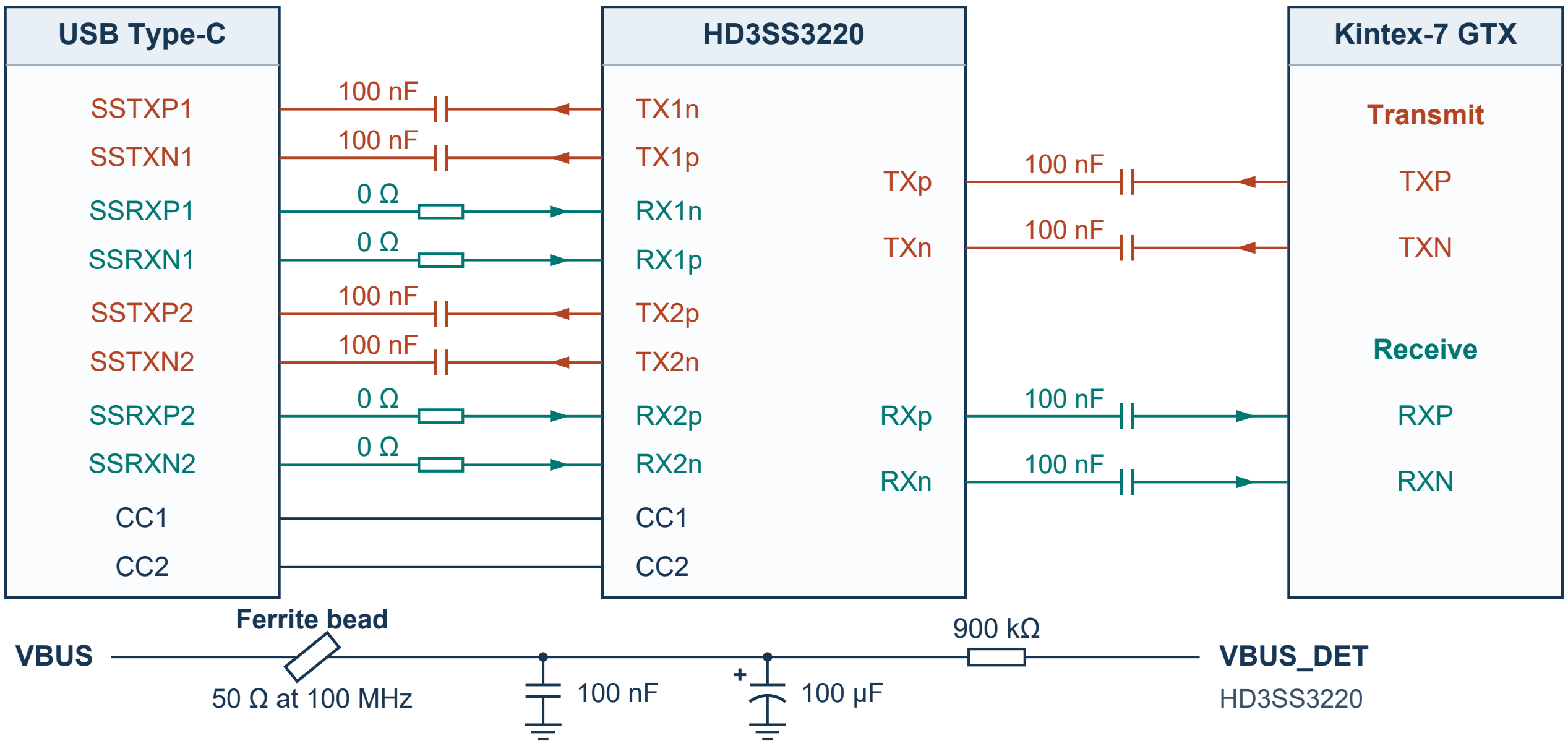

**Fig. 2.** USB Type-C signal paths and VBUS sensing, redrawn from Ref. [16]. TX and RX refer to the FPGA. At 100 MHz, the ferrite bead has a typical impedance of 50 Ω and a specified minimum of 35 Ω [17].

## 3.5 Logic and memory resources

We derived the functional counts in Table 2 from the routed Vivado 2024.1 design by subtracting the integrated logic analyzers (ILAs), virtual I/O cores, debug hub and dedicated trace and trigger logic. Shared logic remains in the counts.

**Table 2.** Post-route resource use on the XC7K410T. Utilization is the functional count divided by the available capacity. Block RAM is expressed in units of 36 Kbit.

| Resource | Full design | Functional | Available | Utilization (%) |
| --- | ---: | ---: | ---: | ---: |
| Look-up tables (LUTs) | 59,691 | 52,470 | 254,200 | 20.64 |
| Flip-flops (FFs) | 67,943 | 56,035 | 508,400 | 11.02 |
| Block RAM (36 Kbit) | 213 | 13 | 795 | 1.64 |
| DSP48E1 slices | 0 | 0 | 1,540 | 0.00 |
| GTX channels | 1 | 1 | 16 | 6.25 |

Of the 13 functional block RAMs, seven serve the bulk protocol adapter, two the receive path, three the transmit path and one the loopback application. The data path uses no external memory.

# 4 Full-duplex throughput measurements

## 4.1 Loopback workload and data verification

The Windows host issued asynchronous WinUSB reads and writes with up to eight requests outstanding in each direction. Each 2 MiB request comprised 2,048 full-size bulk packets with 1,024 payload bytes per packet. The host used a 10 MHz performance counter to timestamp every submission and completion.

The host generated each 64-bit payload word from a fixed seed and its position in the stream. On readback, it regenerated the expected word at the same offset and compared every byte. This pattern reveals reordering even when the packets have identical lengths.

Both runs used the same test sequence and the same bitstream for the XC7K410T-2. The routed design met timing, with worst setup and hold slacks of 0.009 ns and 0.014 ns, respectively. Run A was the baseline. In run B, we also armed an ILA to detect EP1 retry acknowledgments and used a separate trigger to capture the transmit stream before GTX serialization.

In each direction the host first completed eight warm-up requests (16 MiB). After both queues drained, it issued 32,768 steady-state requests per direction (64 GiB). The full run therefore transferred 68,736,253,952 payload bytes in each direction.

## 4.2 Timing both directions over a common interval

The read and write queues need not start or finish together. We take $t_0$ as the earliest submission and $t_1$ as the latest completion across both queues in the interval of interest. For $B_d$ payload bytes completed in direction $d$, the mean rate is

$$R_d = \frac{B_d}{10^6(t_1 - t_0)} \text{ MB/s}, \qquad d \in \{\text{IN}, \text{OUT}\}. \tag{1}$$

Time is in seconds and 1 MB is $10^6$ bytes. Only application data from completed requests enter the numerator. The full-run rate includes warm-up; the steady-state rate excludes it. Equal byte counts and a common elapsed time give equal mean rates in the two directions by construction.

We quantified concurrency as the fraction of the steady-state interval during which both queues had at least one pending request. This measures overlap at the host, not the fraction of time occupied by packets on the wire. The two queue histories were reconstructed from the submission and completion times of all steady-state requests.

## 4.3 Throughput over successive 1 GiB intervals

To resolve variations in each direction, we grouped the steady-state requests in order of completion into 64 intervals of 512 requests each. Let $c_{d,k}$ denote the completion time of the last request in interval $k$ and $c_{d,0}$ the final warm-up completion time in direction $d$. Each interval contains $2^{30}$ bytes, giving

$$r_{d,k} = \frac{2^{30}}{10^6(c_{d,k} - c_{d,k-1})} \text{ MB/s}, \qquad k = 1, \ldots, 64. \tag{2}$$

# 5 Results and discussion

## 5.1 Sustained throughput

All returned bytes matched the expected sequence. Reads and writes overlapped for more than 99.99% of each steady-state interval. The mean rates in Table 3 differ by only 0.81 MB/s (0.09%) over the full runs.

**Table 3.** Payload rates per direction from Eq. (1). Full-run figures include warm-up.

| Run and condition | Full run (s) | Full run (MB/s) | Steady state (s) | Steady state (MB/s) |
| --- | ---: | ---: | ---: | ---: |
| A: Baseline | 77.9756 | 881.51 | 77.9555 | 881.52 |
| B: ILA capture | 78.0473 | 880.70 | 78.0271 | 880.71 |

At 10 Gbit/s, 128b/132b encoding leaves 1,212.12 MB/s per direction before protocol overhead. Both runs sustained 72.7% of this rate after accounting for headers, checksums, link commands and idle time.

## 5.2 Throughput variation within each run

Figure 3 uses separate completion times for IN and OUT in Eq. (2), revealing differences that the common timing interval in Table 3 averages out.

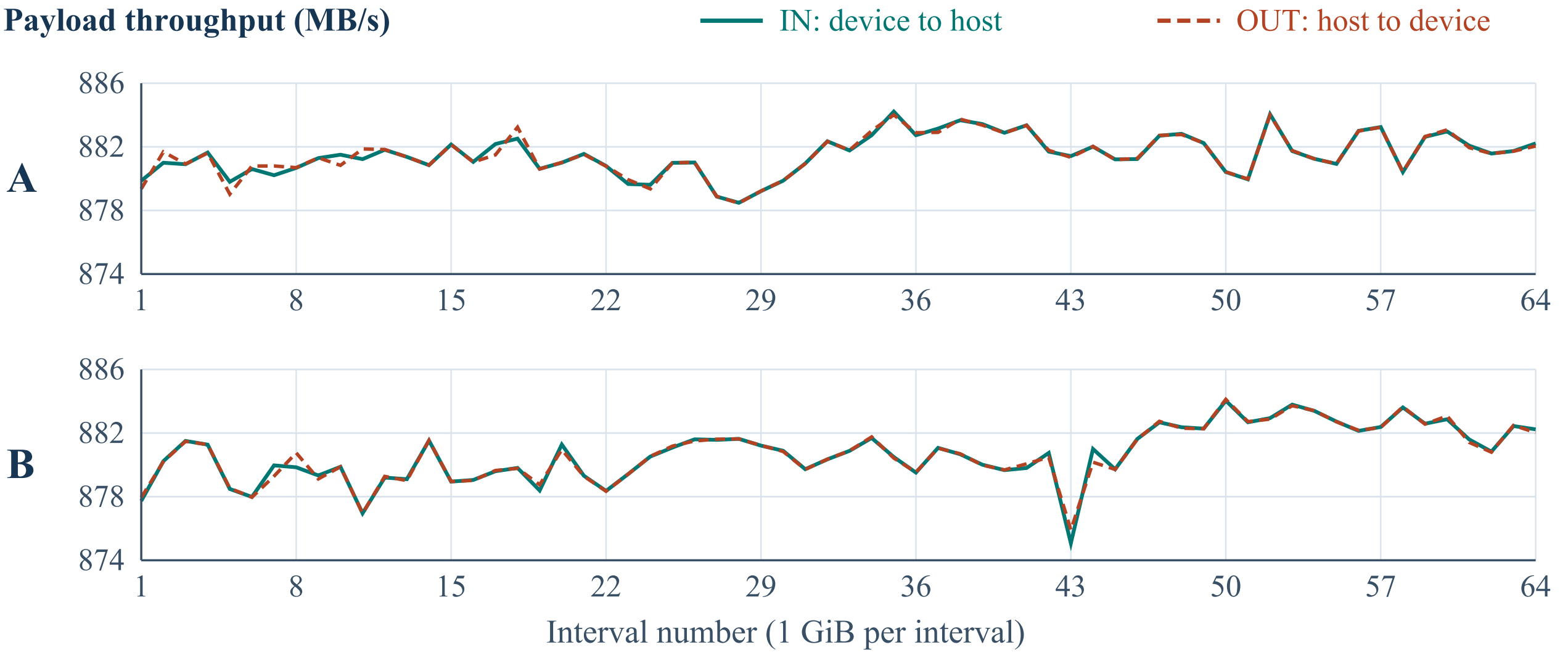

**Fig. 3.** Payload rates in consecutive 1 GiB intervals for the baseline (A) and the run with on-chip capture (B). Solid lines denote IN; dashed lines denote OUT.

Rates ranged from 878.46 to 884.22 MB/s in run A and 875.07 to 884.12 MB/s in run B. The lowest rates occurred in interval 43 of run B: 875.07 MB/s for IN and 875.90 MB/s for OUT.

## 5.3 Matching transmitted packets to the host sequence

The EP1 retry acknowledgment monitor did not trigger in run B. A separate packet-activity trigger captured the transmit stream. We used SKP ordered sets to recover block boundaries and scrambler state. Decoding 424 blocks yielded five complete EP1 IN packets with sequence numbers 13 to 17 and 1,024 payload bytes each.

Packet numbers repeat every 32 packets. The first eight payload bytes uniquely identified the first packet among candidates with the same number. All 5,120 bytes matched the five corresponding packets in the host sequence, and all five CRC-32 checks passed.

## 5.4 Residual bit errors in the returned payload

The observed residual bit error rate is the number of mismatched bits divided by the number of bits checked, $N$. Each bit traversed both OUT and IN but was checked only once, on return to the host. Table 4 excludes warm-up data and does not count the five captured packets a second time.

**Table 4.** Steady-state readback results. The last column gives the one-sided 95% upper confidence limit on the residual bit error probability under the binomial model.

| Run | Readback (GiB) | Bits checked | Bit errors | 95% upper limit ($\times 10^{-12}$) |
| --- | ---: | ---: | ---: | ---: |
| A | 64 | 549,755,813,888 | 0 | 5.45 |
| B | 64 | 549,755,813,888 | 0 | 5.45 |
| Pooled | 128 | 1,099,511,627,776 | 0 | 2.72 |

The host detected no mismatches in $N = 2^{40}$ bits. If errors are independent with the same probability $p$ in both runs, the probability of zero mismatches is $(1 - p)^N$. Setting this probability to 0.05 gives the exact one-sided 95% upper confidence limit [18]:

$$p_U = 1 - 0.05^{1/N} \approx 2.72 \times 10^{-12}. \tag{3}$$

Both runs used the same sequence. Bursts or pattern-dependent errors could violate the independence assumption. USB error detection and retransmission can prevent link errors from reaching the host. Equation (3) therefore applies to the returned payload, not to the raw physical-layer bit error rate.

## 5.5 Comparison of full-duplex throughput

Table 5 compares concurrent IN and OUT transfers. At a line rate of 10 Gbit/s, USB3-PIPE uses a 40-bit transceiver interface at 250 MHz on the GTY and an 80-bit interface at 125 MHz on the GTR12 [9, 10]. The Kintex-7 GTX in our design transfers 64-bit words at 156.25 MHz.

**Table 5.** Full-duplex Gen 2×1 payload rates. The bit widths in the configuration column refer to the USB3-PIPE link layer. Our results include warm-up.

| Core and FPGA | Configuration | Request size | IN (MB/s) | OUT (MB/s) |
| --- | --- | ---: | ---: | ---: |
| USB3-PIPE, XCKU3P [9] | 64 bit, 120 s | 64 KiB | 619 | 736 |
| USB3-PIPE, XCKU3P [9] | 64 bit, MaxBurst 16 | 64 KiB | 644 | 757 |
| USB3-PIPE, GW5AST-138B [10] | 128 bit, 3 × 4 s | 64 KiB | 589 | 522 |
| This work, XC7K410T | A: Baseline | 2 MiB | 881.51 | 881.51 |
| This work, XC7K410T | B: ILA capture | 2 MiB | 880.70 | 880.70 |

USB3-PIPE generates and checks separate IN and OUT streams [19]. Our loopback returns the data written by the host, preserving byte order. Differences in hosts, request sizes and workloads mean that the rates characterize complete systems rather than the effect of the transceiver alone.

The single GTX channel sustained more than 880 MB/s in each direction simultaneously. All 256 rates measured over successive 1 GiB intervals exceeded 800 MB/s. The lowest rate, 875.07 MB/s, was 9.4% above the target.

## 6 Conclusion

We mapped 16 consecutive 132-bit blocks onto 33 parallel 64-bit words to implement a 10 Gbit/s USB link on a Kintex-7 GTX. To our knowledge, these are the first reported measurements of full-duplex USB 3.2 Gen 2×1 bulk throughput on a Kintex-7 FPGA without an external USB PHY.

Separate link-layer replay storage allowed the loopback application to sustain 881.51 and 880.70 MB/s per direction in two runs with a 4 KiB on-chip payload buffer and no external memory. The host detected no bit mismatches in 128 GiB of steady-state readback. The measured rates meet the 800 MB/s target in both directions for concurrent detector readout and calibration.

## Acknowledgments

This work was supported by the National Natural Science Foundation of China under Grant No. 12375192.